\documentclass{achemso}
\usepackage[version=3]{mhchem}
\usepackage{titlecaps}
\Addlcwords{the of into}
\usepackage{chemformula} % Formula subscripts using \ch{}
\usepackage[T1]{fontenc} % Use modern font encodings
\usepackage{enumitem}
\usepackage{graphics}
\usepackage{bm}
\usepackage[normalem]{ulem}
\usepackage[symbol]{footmisc}
\usepackage{multirow}
\usepackage[normalem]{ulem}
\SectionNumbersOn

\usepackage{makecell}

\usepackage{soul}
\usepackage{xr}
\makeatletter
\newcommand*{\addFileDependency}[1]{% argument=file name and extension
  \typeout{(#1)}
  \@addtofilelist{#1}
  \IfFileExists{#1}{}{\typeout{No file #1.}}
 }
\makeatother

\newcommand*{\myexternaldocument}[1]{%
     \externaldocument{#1}%
     \addFileDependency{#1.tex}%
     \addFileDependency{#1.aux}%
 }
\myexternaldocument{si}

\author{Valerii Andreichev, Sena Aydin, Kham Lek Chaton, Mitradip Das,
  Anisha Gupta, Raidel Martin-Barrios, Cangtao Yin}
\affiliation{Department of Chemistry, University of Basel,
  Klingelbergstrasse 80, CH-4056 Basel, Switzerland} \author{Markus
  Meuwly}\email{m.meuwly@unibas.ch} \affiliation{Department of
  Chemistry, University of Basel, Klingelbergstrasse 80, CH-4056
  Basel, Switzerland}

\title[]{On Data Sets for Machine-Learned Energy Functions}

\begin{document}

\begin{abstract}
Quantum chemical data sets are an essential ingredient for conceiving
machine-learned energy functions. Their quality, composition, and
configurational coverage are crucial to the reliability and
transferability of the resulting models. This work examines how
data-set design influences the accuracy, transferability, and
stability of machine-learned energy functions through representative
examples involving conformational sampling, reactive potential energy
surfaces, condensed-phase simulations, and extensions across chemical
space. The examples illustrate how missing configurational regions,
inappropriate allocation of training structures, inconsistent
reference energies, and insufficient treatment of long-range or
many-body interactions can lead to models that perform well on
conventional test sets yet fail in molecular simulations. Conversely,
chemically informed sampling, targeted refinement, and judicious
selection of electronic-structure methods can improve predictive
reliability without requiring exhaustive data generation. These
considerations highlight the importance of designing and validating
quantum-chemical data sets according to the intended application,
rather than exclusively relying on data-set size or conventional error
metrics alone.
\end{abstract}

\section{Introduction}
Machine-learned potential energy surfaces (PESs) have emerged as a
powerful approach for bridging the gap between the accuracy of
electronic structure calculations and the computational efficiency
required for extensive molecular dynamics
simulations.\cite{unke2021machine,MM.review:2023,smith2018less,Chmiela2018,MM.rev:2021}
By learning the relationship between molecular geometry and potential
energy from quantum-chemical reference calculations, these models
enable the exploration of molecular processes over time and length
scales that would otherwise be impossible. However, the accuracy,
robustness, and transferability of machine-learned PESs depend
critically on the quality, diversity, and coverage of the underlying
reference data. In particular, the choice of electronic structure
method and the sampling of molecular configurations determine how
reliably a model can describe equilibrium structures, large-amplitude
motions, and regions of configuration space relevant to chemical
reactions.\cite{MM.rev:2021} Consequently, the generation and
systematic assessment of quantum-chemical data sets constitute central
challenges in the development of reliable machine-learned PESs.\\

\noindent
Different representation techniques and computational targets
(observables) require particular considerations when constructing such
data sets. Data sets are the ``bread and butter'' of every
machine-learned model. The quality, completeness, and coverage of a
particular data set ultimately decides on the quality and utility of
the trained model. For machine-learned energy functions (aka ML-PES,
MLIP) the challenges are particularly pertinent.\\

\noindent
A central question addressed in this work is how the size and
composition of the training set influence the stability of ML-driven
molecular dynamics simulations. Although all datasets originate from
the same parent ensemble, variations in the number and type of sampled
configurations can lead to significant differences in model
behavior. In particular, models trained on reduced datasets or
datasets lacking specific classes of conformations may encounter
regions of configuration space that are insufficiently represented
during training, potentially resulting in unphysical forces, poor
extrapolation behavior, and simulation instabilities.\\

\noindent
Constructing reliable training datasets remains a central challenge in
developing machine-learned potential energy surfaces
(ML-PESs). Although modern machine-learning models can achieve
excellent agreement with quantum-chemical reference data, low
prediction errors on conventional test sets do not necessarily
translate into accurate and stable molecular dynamics
simulations.\cite{fonseca:2021,fu:2022} The predictive reliability of
these models depends critically on the diversity and
representativeness of the training configurations, particularly their
coverage of regions of configuration space relevant to the intended
simulations.\cite{liu:2023} Inadequate sampling of less frequently
visited conformations, highly distorted geometries, or rare but
dynamically important configurations can therefore lead to substantial
errors when trajectories explore regions poorly represented in the
training data, potentially resulting in unphysical dynamics or
numerical instabilities.\cite{fonseca:2021,fu:2022,liu:2023}\\

\noindent
Molecular Dynamics (MD) simulation is a powerful tool for sampling the
accessible phase space of a molecular system and obtaining structural,
thermodynamic, and dynamical observables\cite{thompson:2022}. Under
the assumption of ergodicity, thermodynamic averages are estimated
from time averages along a sufficiently long MD
trajectory.\cite{allen:2017} However, an atomistic potential intended
for general molecular simulation must simultaneously balance
Efficiency, Accuracy, Scalability or Transferability
“EAST”\cite{huang:2023,dauber2019biomolecular,hagler2019force,mackerell2004empirical,unke2021machine,poltavsky2021machine}. Traditional
force fields such as CHARMM, AMBER and OPLS relies on approximate
mechanistic functions often fitted on combinations of either
\textit{ab initio} or experimental data. Depending on the force-field
family, parametrization targets have included gas-phase geometries,
vibrational spectra, torsional and intermolecular interaction
energies, electrostatic potentials, molecular volumes, densities,
heats of vaporization, solvation properties and other condensed-phase
observables\cite{cornell1995second,jorgensen1996development,mackerell1998all}. Their
relatively simple functional forms are responsible for the exceptional
efficiency and scalability of classical MD; spatial-decomposition
algorithms, for example, have enabled short-range classical MD to
scale to extremely large systems\cite{plimpton1995fast}. A simplistic
functional form of the force field makes the dynamics efficient and
scalable, but fails miserably in accuracy and transferability.  In
conventional additive fixed-charge force fields, non-bonded
electrostatics and van der Waals interactions are predominantly
represented by pairwise-additive terms, while electronic polarization
is incorporated only implicitly through
parametrization\cite{MM.explicit:2026,MM.ff:2024}. Atom-centered point
charges cannot also faithfully reproduce strongly anisotropic
electron-density distributions such as lone pairs and
$\sigma$-holes\cite{MM.mtp:2016}. The development of explicit Drude
oscillators for polarization\cite{lamoureux2003simple} and
off-centered charges or multipoles for electrostatic anisotropy
therefore represents direct attempts to overcome these
limitations\cite{MM.mdcm:2017,MM.kmdcm:2024,MM.fmdcm:2022,mm.dcmnet2026}. Consequently,
although conventional force fields have been remarkably successful,
their standard functional forms can struggle to represent
environment-dependent polarization, electrostatic anisotropy,
nonadditive many-body effects, and strongly configuration-dependent
short-range intermolecular interactions with uniform accuracy across
chemical
environments\cite{MM.explicit:2026,MM.ff:2024,reddy2016accuracy}. A
potential solution is the introduction of explicitly polarizable
many-body contributions; another is QM/MM, which is very localized and
often computationally
demanding\cite{warshel1976theoretical,maseras1995imomm}.\\

\noindent
An alternative avenue is offered by Machine-learned potential energy
surfaces. Beginning with high-dimensional neural-network
potentials\cite{behler2007generalized} and Gaussian Approximation
Potentials\cite{bartok:2013}, and followed by architectures such as
SchNet\cite{Schutt2017SchNet}, Deep
Potential\cite{Zhang2018DeepPotential},
NequIP\cite{Batzner2022NequIP}, and MACE\cite{Batatia2022MACE},
increasingly expressive representations have been developed to
approach first-principles accuracy while retaining substantially
greater computational efficiency than direct electronic-structure
MD. A complementary strategy is a hybrid ML/MM formulation, where
chemically demanding short- and intermediate-range interactions are
described by ML while physically appropriate long-range terms are
retained analytically, with the two regimes connected through a smooth
and differentiable partitioning or switching
procedure\cite{MM.explicit:2026}.\\

\section{Methods}
This chapter briefly summarizes common technical aspects used in the
Results Section. More details on the kernel- and NN-based approaches
can be found in previous
publications.\cite{MM.rkhs:2017,MM.physnet:2019}\\

\subsection{Reproducing Kernel Hilbert Spaces for PESs}
One powerful method to construct accurate kernel-based PESs uses
reproducing kernel Hilbert spaces
(RKHSs)\cite{rabitz:1999,MM.rkhs:2017} The theory of reproducing
kernel Hilbert spaces states that for $N$ discrete training values
$f_i = f(\mathbf{x}_i)$ of a function $f(\mathbf{x})$ at locations
$\mathbf{x}_i$, $f(\mathbf{x})$ at arbitrary position $\mathbf{x}$ can
always be approximated as a linear combination of kernel products
\cite{scholkopf2001generalized}
\begin{equation}
\widetilde{f}(\mathbf{x}) = \sum_{i = 1}^{N} c_i
K(\mathbf{x},\mathbf{x}_i)
\label{eq:RKHS_function}
\end{equation}
Here, the $c_i$ are coefficients and $K(\mathbf{x},\mathbf{x'})$ is
the reproducing kernel of the RKHS. The coefficients $c_i$ satisfy the
linear relation
 \begin{equation}
 f_j = \sum_{i = 1}^{N} c_i K_{ij}
 \label{eq:RKHS_coefficient_relation}
 \end{equation}
where $i$ and $j$ are both elements of the training set and the
symmetric, positive-definite kernel matrix $K_{ij} =
K(\mathbf{x}_i,\mathbf{x}_j)$. Consequently, the coefficients $c_{i}$
can be obtained from the known training values $f_i$ by solving
Eq.~\ref{eq:RKHS_coefficient_relation} for the unknowns $c_i$ using,
e.g.\ Cholesky decomposition.\cite{golub2012matrix} With the
coefficients $c_i$ determined, the function value for an arbitrary
input $\mathbf{x}$ can be calculated using
Eq.~\ref{eq:RKHS_function}. Derivatives of $\widetilde{f}(\mathbf{x})$
can also be calculated analytically by replacing the kernel function
$K(\mathbf{x},\mathbf{x'})$ in Eq.~\ref{eq:RKHS_function} with its
corresponding derivative.\\

\noindent
$D$-dimensional kernels can be written as tensor products of
one-dimensional kernels $k(x,x')$
\begin{equation}
K(\mathbf{x},\mathbf{x'}) = \prod_{d=1}^{D} k^{(d)}(x^{(d)},x'^{(d)})
\label{eq:multidimensional_kernel}
\end{equation}
Also, explicit physical knowledge can be encoded in the kernel
functions $k(x,x')$, for example the correct dominant asymptotic decay
for long range interactions.\cite{soldan:2000} Explicit radial kernels
include the reciprocal power decay kernel\cite{ho1996general}
\begin{equation}
k_{n,m}(x,x') = n^2
x_{>}^{-(m+1)}\mathrm{B}(m+1,n)_2\mathrm{F}_1\left(-n+1,m+1;n+m+1;\dfrac{
  x_{<}}{x_{>}}\right)
\label{eq:reciprocal_power_kernel}
\end{equation}
where $x_{>}$ and $x_{<}$ are the larger and smaller of $x$ and $x'$,
the integer $n$ determines the smoothness and $m$ controls the
long-range decay (e.g.\ $m=5$ for dispersion), $\mathrm{B}(a,b)$ is
the beta function and $_2\mathrm{F}_1(a,b;c;d)$ is the Gauss
hypergeometric function.\\

\noindent
Related kernel-based approaches include kernel ridge regression and
Gaussian process
regression,\cite{kolb2017representing,wang2022gaussian,belfiore2026comparative}
as well as symmetric gradient-domain machine learning
(sGDML),\cite{Chmiela2018,Chmiela2019} which incorporates molecular
symmetries and force information to construct accurate,
energy-conserving molecular force fields.  More recently, hybrid
architectures in which kernel functions are used to construct
molecular descriptors for neural networks have also been
developed.\cite{MM.kernn:2026,MM.heh:2025}\\

\subsection{PhysNet for Training Neural Network-Based ML-PESs}
The NN-based ML-PESs in the present work were trained using the
PhysNet architecture.\cite{MM.physnet:2019} The loss function to be
optimized
\begin{equation}
  \label{eq:loss}
\begin{aligned}
\mathcal{L} &= w_E \left| E - E^{\text{ref}} \right| + \frac{w_F}{3N}
\sum_{i=1}^{N} \sum_{\alpha=1}^{3} \left| -\frac{\partial E}{\partial
  r_{i,\alpha}} - F^{\text{ref}}_{i,\alpha} \right| \\ &+ w_Q \left|
\sum_{i=1}^{N} q_i - Q^{\text{ref}} \right| + \frac{w_p}{3}
\sum_{\alpha=1}^{3} \left| \sum_{i=1}^{N} q_i r_{i,\alpha} -
p^{\text{ref}}_{\alpha} \right| + \mathcal{L}_{\text{nh}}.
\end{aligned}
\end{equation}
included energies ($E^{\text{ref}}$), forces
($F^{\text{ref}}_{i,\alpha}$), the total charge ($Q^{\text{ref}}$),
and dipole moments ($p^{\text{ref}}_{\alpha}$) for $N$ training
structures and was minimized using the Adam
optimizer,\cite{kingma:2014,reddi:2019} and $\alpha$ refers to the
three Cartesian components of the vectorial quantities,
respectively. The hyperparameters $w_i$ $i \in \{ E, F, Q, p \}$
differentially weigh the contributions to the total loss and were $w_E
= 1$, $w_F \sim 52.92$, $w_Q \sim 14.39$ and $w_p \sim 27.21$,
respectively. Regularization of the loss function is controlled by the
term $\mathcal{L}_{\text{nh}}$.\cite{MM.physnet:2019} PhysNet predicts
energies and fluctuating, atom-centered point charges whereas forces
required for MD simulations are determined through
backpropagation.\cite{rumelhart:1986}\\

\noindent
PhysNet is a graph-based, message-passing NN
(MPNN).\cite{scarselli:2009} The architecture comprises an input
layer, several hidden layers ("modules") and one output layer. Each
module in PhysNet consists of an interaction block and several
residual blocks to facilitate training as the depth of the NN
increases. In the present work, 5 hidden layers were used as in
previous work.\cite{MM.tl:2021,MM.criegee:2021} Input to train the
NN-PES are nuclear charges \textbf{$Z$} and positions $\mathbf{R}$ of
all atoms of a molecule together with energies, forces and dipole
moments from electronic structure
calculations.\cite{MM.physnet:2019,MM.physnet:2023,MM.review:2023,MM.charmm:2024}
The feature vectors which describe each atom within the local chemical
environment are iteratively refined. The components of the feature
vectors, which have length 128 throughout this work, were randomly
initialized between $\pm \sqrt{3}$. As the messages propagate through
the NN, the atomic feature vectors are refined to minimize the total
loss function (Eq. \ref{eq:loss}).\cite{MM.physnet:2019}\\

\section{Results}
The following examples illustrate different challenges encountered in
constructing data sets for machine-learned energy functions. These
include sampling relevant conformational and reactive regions,
describing different chemical environments, extending the accessible
chemical space, and selecting appropriate electronic-structure
methods. Rather than treating the number of configurations as the sole
measure of data-set quality, the examples examine how the composition
and construction of a data set affect the resulting model and its
ability to describe physically relevant properties.\\

\subsection{Data Sets for Conformational Sampling}
Tripeptides are an interesting class of systems for the present
purpose. On the one hand, they are sufficiently complex to feature
effects such as formation of secondary ``protein-''like structures,
including $\alpha-$ and $\beta-$like motifs, i.e. helices and
sheets. On the other hand, they are sufficiently small to still allow
state-of-the art high-level quantum chemical calculations, e.g. at the
RI-MP2 or DLPNO-CCSD(T) levels of theory. Most importantly,
experimental data for comparison is available for a number of them. To
investigate these challenges systematically, a series of datasets was
generated for cationic trialanine (cAAA), AFA, and AMA, which are
discussed in the following.\\

\noindent
For the problem at hand (characterizing conformational space and
infrared spectroscopy of tripeptides) it is important that i) the
reference dataset contains sufficiently diverse structures
representative of the full $[\phi,\psi]$ Ramachandran map and ii) that
during the MD simulations no chemical bonds break or form. To satisfy
these two criteria, the $[\phi, \psi]$ maps are determined from MD
simulations using the CHARMM36 force field\cite{charmm36m:2017} and
the bonds involving hydrogen atoms (X-H) are softened to sample
sufficiently wide ranges. The impact of including or excluding such
configurations from the training set was therefore examined
explicitly.\\

\noindent
The data sets for the three tripeptides considered - cAAA, AFA, and
AMA - contain a total of 12'500, 25'000, and 30'000 structures,
respectively. The PhysNet model was trained on varying numbers of
reference structures which included the full data set (S-full), 75 \%
of the data (S-75), and 50 \% of the data (S-50). The data sets were
generated in comparable but not absolutely identical fashions. For all
of them, MD simulations in the gas phase and in water
(TIP3P)\cite{tip3p} were carried out using the CHARMM36m
parametrization.\cite{charmm36m:2017} Additional samples were
generated from softened XH-bonds involving hydrogen atoms, i.e. CH,
NH, and OH-bonds. All three models for cAAA were trained using the
Asparagus software on CPUs.\cite{MM.asparagus:2025}\\

\begin{table}[h!]
    \centering
    \caption{RMSE and MAE (in brackets) for energy (kcal/mol), force
      (kcal/mol$\times$\AA), and dipole moment (Debye) values for each
      tripeptide (cAAA, AFA, and AMA) on its own 10 \% test split. See
      Table \ref{sitab:ml_performance_commonset} for test errors on
      the fully independent test sets. }
    \label{tab:ml_performance}
    \begin{tabular}{llccc}
        \hline
        Tripeptide & Model & Energy & Force & Dipole Moment \\
        \hline
        \multirow{3}{*}{cAAA}
        & S-full & 0.65(0.43) & 0.98(0.64) & 0.08(0.06)  \\
        & S-75 & 0.62(0.43) & 1.03(0.67)  & 0.09(0.07) \\
        & S-50 & 1.01(0.71) & 1.54(1.04) & 0.12(0.09) \\
        \hline
        \multirow{3}{*}{AFA}
        & S-full & 0.56(0.42) & 0.89(0.64) & 0.08(0.07) \\
        & S-75 & 0.63(0.48) & 0.98(0.71) & 0.10(0.07) \\
        & S-50 & 0.51(0.39) & 0.84(0.60) & 0.08(0.06) \\
        \hline
        \multirow{3}{*}{AMA}
        & S-full & -- & -- & -- \\
        & S-75 & -- & -- & -- \\
        & S-50 & -- & -- & -- \\
        \hline
    \end{tabular}
\end{table}

\noindent
Additionally for AMA, Normal Mode Sampling (NMS) at 1000K was employed
to sample and cover longer heavy atom--hydrogen separations. This was
found necessary to avoid dissociation of the hydrogen atoms for
simulations in solution. For AFA and AMA replica exchange simulations
generated additional samples in local minima of the Ramachandran
map. Reference energies in all cases were determined at the RI-MP2
level of theory using the def2-SVP basis set. All models were trained
using the Asparagus software on graphical processing units
(GPUs).\cite{MM.asparagus:2025}\\

\noindent
{\it Cationic Ala-Ala-Ala:} Trialanine (AAA) is one of the most
thoroughly researched
tripeptides.\cite{woutersen:2000,woutersen:2002-2,Hamm.pnas.2001,Schweitzer-Stenner.jacs.2001,Woutersen:2001,Mu.jpcb.2002,Graf2007,Gorbunov2007,Oh2010,toal:2013,Xiao2014,tokmakoff:2018,MM.ala:2021}
Experimentally, the conformational ensembles were studies using
multi-dimensional infrared (IR)
spectroscopy\cite{Hamm.pnas.2001,tokmakoff:2018,Xiao2014,Oh2010} which
found conformational heterogeneity of the
peptide.\cite{woutersen:2002-2} More recent MD simulations using
multipolar electrostatics\cite{MM.ala:2021} or machine-learned energy
functions \cite{MM.tripeptide:2026} established that in solution a
PPII conformation is preferred. This is also consistent with a
combined experimental/simulation work using Bayesian
refinement.\cite{tokmakoff:2018}\\

\begin{table}[h!]
    \centering
    \caption{RMSE and MAE (in brackets) for energy (kcal/mol), force
      (kcal/mol/\AA\/), and dipole moment (Debye) for the three
      tripeptides (cAAA, AFA, and AMA) using different PhysNet
      models. (i) Training on one region (blue) and evaluating on the
      other region (red), see Figure \ref{fig:aaa}C, \ref{fig:afa}C,
      and \ref{fig:ama}C; (ii) including both regions in the training
      set. }
    \label{tab:ml_region_performance}
    \begin{tabular}{llccc}
        \hline
        Tripeptide & Training setup & Energy & Force & Dipole Moment \\
        \hline
        \multirow{2}{*}{cAAA}
        & Blue region &  8.28 (6.63) & 7.88 (4.35) & 0.25 (0.19) \\
        & Both regions & 0.52 (0.33) & 0.91 (0.55) & 0.08 (0.06) \\
        \hline
        \multirow{2}{*}{AFA}
        & Blue region & 11.45 (10.85) & 4.10 (2.42) & 0.30 (0.23) \\
        & Both regions & 0.42 (0.30) & 0.72 (0.50) & 0.06 (0.05) \\
        \hline
        \multirow{2}{*}{AMA}
        & Blue region  & 22.62 (21.73) & 5.38 (3.24) & 0.39 (0.30) \\
        & Both regions & 0.51 (0.37) & 0.80 (0.52) & 0.08 (0.06) \\
        \hline
    \end{tabular}
\end{table}

\begin{figure}[h!]
    \centering
    \includegraphics[width=1\linewidth]{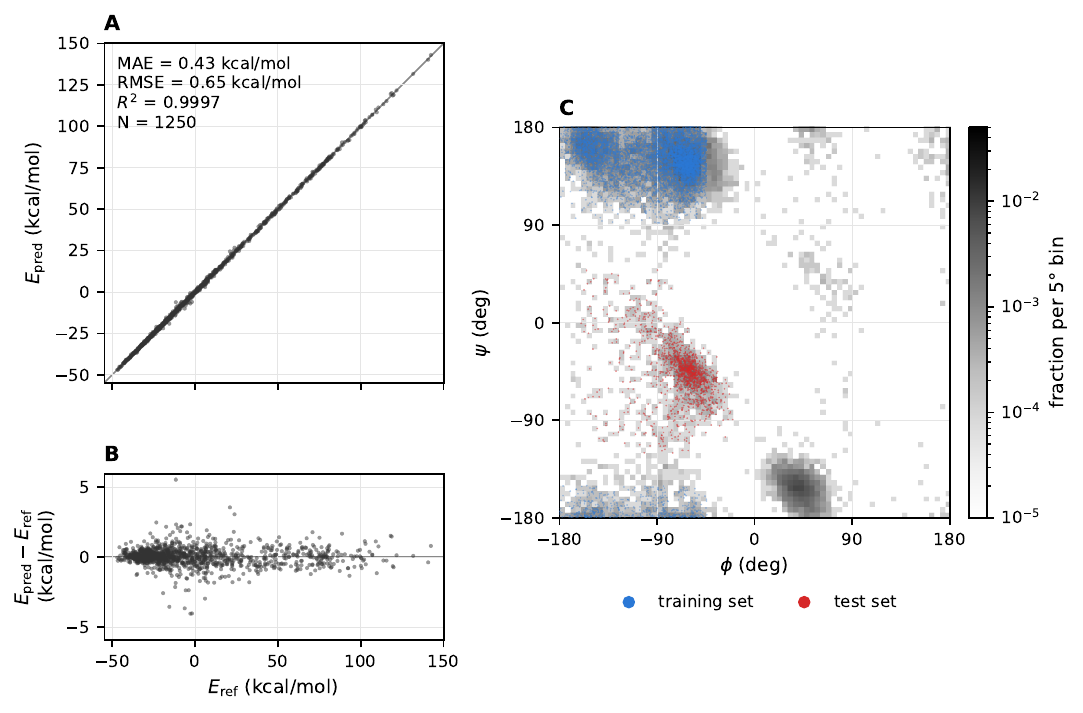}
    \caption{Model quality of ML-PES for cAAA. Panel A: Predicted
      versus reference energy for the 1250 test structures. The line
      marks perfect agreement. Panel B: Prediction error,
      $E_\mathrm{pred} - E_\mathrm{ref}$, versus the reference energy
      for the same structures. Energies (in kcal/mol) are relative to
      a reference structure (MAE = 0.43~kcal/mol, RMSE =
      0.65~kcal/mol, $R^2 = 0.9997$).  The test structures are a
      random 10\,\% of the whole dataset. Panel C: Ramachandran plot
      for the central Ala-residue ($\phi$, $\psi$). The grey
      background is the whole dataset (12500 structures), shown as the
      fraction of structures per $5^\circ \times 5^\circ$ bin on a log
      scale. Blue points are the training set, the PPII and $\beta$
      regions (7778); red points are the test set, the
      $\alpha_\mathrm{R}$ region (1272).}
    \label{fig:aaa}
\end{figure}

\noindent
Figure \ref{fig:aaa}A together with Table \ref{tab:ml_performance}
reports the performance of the trained model on S-full. Over a range
of $\sim 200$ kcal/mol the MAE$(E)$ and RMSE$(E)$ on the test set
(1250 structures) are 0.43 and 0.65 kcal/mol, respectively, with $R^2
= 0.9997$. Depending on the energy range considered, deviations for
individual structures can reach 5 kcal/mol. For further refinement,
the most pronounced outliers can be included in another round of
training. Figure \ref{fig:aaa}B together with the results from Table
\ref{tab:ml_region_performance} demonstrate the need for sufficient
coverage of conformational space. The Ramachandran map for the middle
residue features a number of basins, including the PPII (blue) and
$\alpha_{\rm R}$ (red) regions in Figure \ref{fig:aaa}C. Training the
ML-PES on the PPII structures yields ${\rm RMSE}(E) = 0.74$
kcal/mol. Evaluating the performance on $\alpha_{\rm R}$ structures,
not included in the training, leads to ${\rm RMSE}(E) = 8.28$
kcal/mol, compared with 0.52 kcal/mol when training a model on both,
PPII and $\alpha_{\rm R}$ structures.\\

\noindent
{\it Ala-Phe-Ala:} Ala–Phe–Ala (AFA) is a particularly interesting
member of the Ala–X–Ala tripeptide family because the aromatic
phenylalanine side chain produces a distinctly structured
conformational ensemble rather than a nearly featureless
extended-chain distribution. Spectroscopic and NMR studies indicate
that AFA in water substantially populates an inverse $\gamma
\gamma-$turn, centered on Phe, while also retaining a significant
extended $\beta \beta-$strand population; estimates of roughly 60\%
$\gamma \gamma-$turn have been reported.\cite{motta:2005} Within the
broader AXA series, AFA therefore serves as a useful model for
examining how a single central side chain can bias backbone
conformational preferences, helping to probe residue-specific effects
in unfolded peptides, folding nucleation, and sequence-dependent
structure formation.\\

\begin{figure}[h!]
    \centering
    \includegraphics[width=1\linewidth]{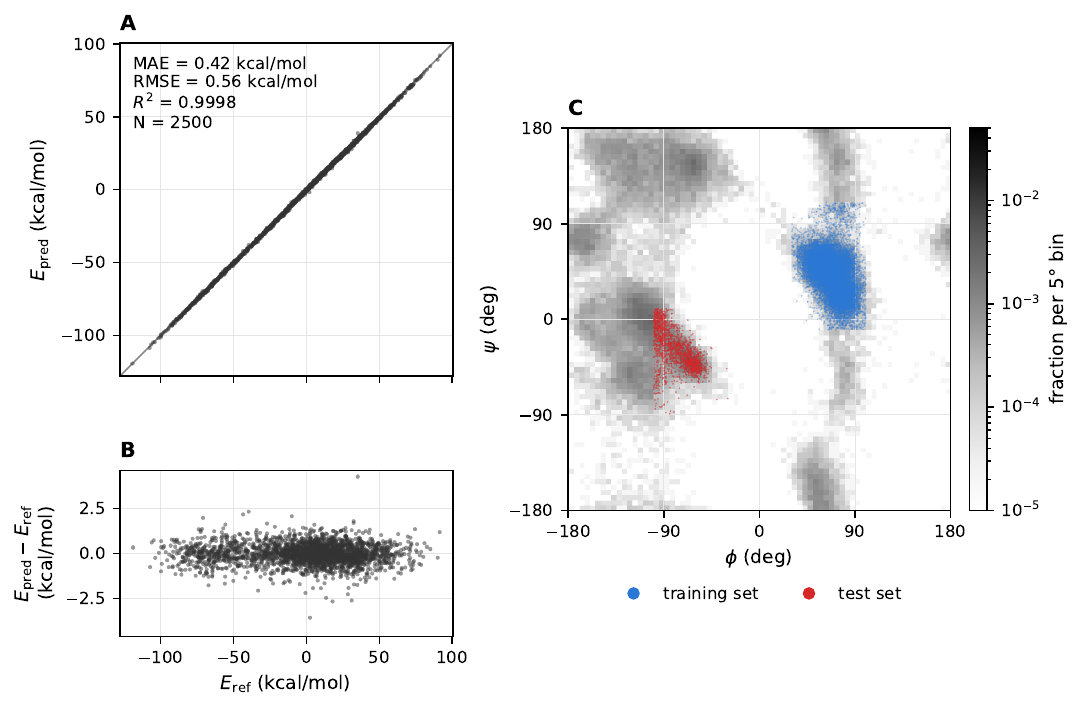}
    \caption{Energy prediction of the model for Ala-Phe-Ala (AFA).
      (A)~Predicted versus reference energy for the 2\,500 test
      structures.  The line marks perfect agreement.  (B)~Prediction
      error, $E_\mathrm{pred} - E_\mathrm{ref}$, versus the reference
      energy for the same structures; A and B share the $x$ axis.
      Energies are relative to a common reference and given in
      kcal/mol (MAE = 0.42~kcal/mol, RMSE = 0.56~kcal/mol, $R^2 =
      0.9998$).  The test structures are a random 10\,\% of the whole
      dataset.  (C)~Ramachandran plot of the central residue ($\phi$,
      $\psi$). The grey background is the whole sampling (50\,000
      structures from conventional and Soft-H sampling in gas phase
      and solution), shown as the fraction of structures per $5^\circ
      \times 5^\circ$ bin on a log scale. Blue points are the training
      set, the $\alpha_\mathrm{L}$ region (14448); red points are the
      test set, the $\alpha_\mathrm{R}$ region (1500).}
    \label{fig:afa}
\end{figure}

\noindent
For the AFA tripeptide model performance as shown in Figures
\ref{fig:afa}A/B is on par with that for cAAA. On the other hand, the
Ramachandran map differs profoundly. There is considerable population
of regions typically "forbidden" in the classical Ramachandran map
compared with cAAA. For example, the regions with $\phi \sim 90^\circ$
are heavily populated which is not the case for AFA, see Figure
\ref{fig:afa}C. Repeating the assessment for training on the blue
regions but evaluating the model for $\alpha-$helical structures (red)
yields ${\rm RMSE}(E) = 11.45$ kcal/mol, compared with 0.42 kcal/mol
when both the regions are included in the training. The model trained
on $\alpha_{\rm L}$ structures yields an ${\rm RMSE}(E)$ of 0.44
kcal/mol using 10 \% of these structures as the test set.\\
    
\noindent
{\it Ala-Met-Ala:} Ala–Met–Ala (AMA) is a useful member of the broader
Ala–X–Ala tripeptide series because the alanine residues provide a
relatively simple, common backbone environment while the central
residue Met isolates the intrinsic conformational influence of a
specific side chain. In the context of systematic spectroscopic work
of AXA peptides, methionine was found to populate PPII-conformations
with comparable probability similar to Ala, Gly, and Leu, whereas
other central residues showed stronger preferences for one basin or
the other.\cite{eker:2004} This makes AMA particularly valuable as an
intermediate case for testing how side-chain chemistry biases the
unfolded-state backbone ensemble.\\

\begin{figure}[h!]
    \centering
    \includegraphics[width=1\linewidth]{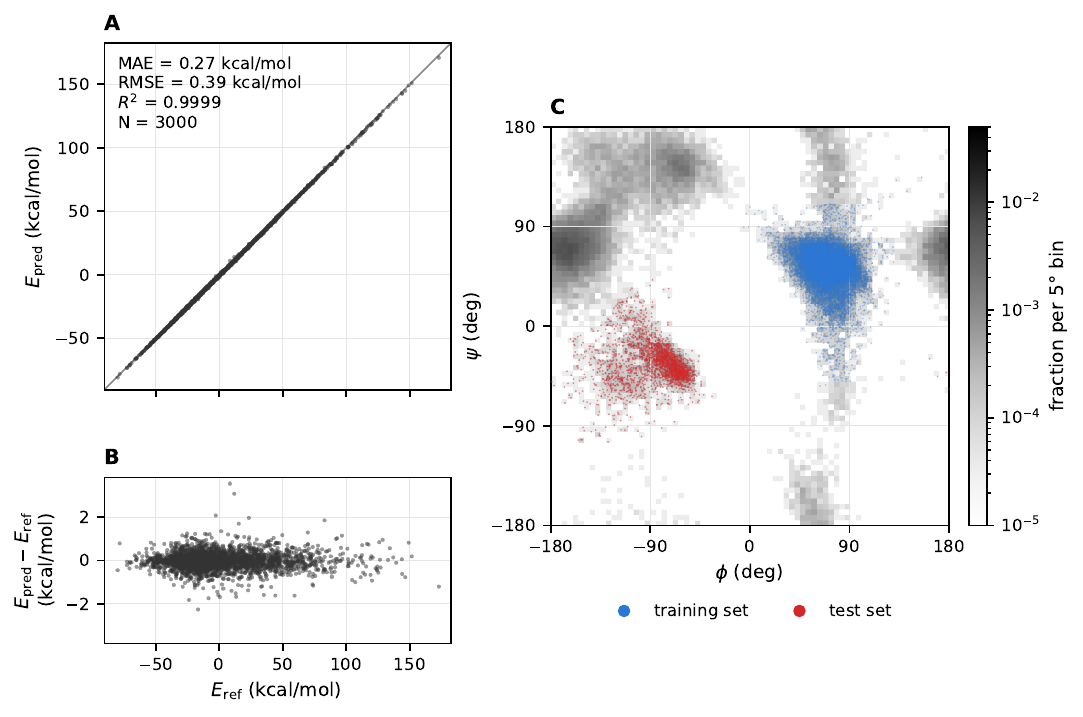}
    \caption{Energy prediction of the model for Ala-Met-Ala (AMA).
      (A)~Predicted versus reference energy for the 3\,000 test
      structures.  The line marks perfect agreement.  (B)~Prediction
      error, $E_\mathrm{pred} - E_\mathrm{ref}$, versus the reference
      energy for the same structures; A and B share the $x$ axis.
      Energies are relative to a common reference and given in
      kcal/mol (MAE$(E)$ = 0.27~kcal/mol, RMSE$(E)$ = 0.39~kcal/mol,
      $R^2 = 0.9999$).  The test structures are a random 10\,\% of the
      whole dataset.  (C)~Ramachandran plot of the central residue
      ($\phi$, $\psi$). The grey background is the whole dataset
      (30000 structures, gas phase and solution), shown as the
      fraction of structures per $5^\circ \times 5^\circ$ bin on a log
      scale. Wells were found by a watershed partition of the
      smoothed, periodic ($\phi$, $\psi$) density.  Blue points are
      the training set, the most populated well, $\alpha_\mathrm{L}$
      (11674); red points are the test set, the $\alpha_\mathrm{R}$
      well (2206).}
    \label{fig:ama}
\end{figure}

\noindent
As a last example, AMA is considered, see Figure \ref{fig:ama}. As
expected, the model performance mirrors that of the two previous
examples with MAE$(E)$ and RMSE$(E)$ of 0.27 and 0.39 kcal/mol,
respectively. Maximum errors on test structures are usually smaller
than 2 kcal/mol, see Figure \ref{fig:ama}B. The Ramachandran map
populates PPII, $\alpha_{\rm L}$, and $\alpha_{\rm R}$ regions
together with sampling $[\phi \sim 90^\circ,\psi \sim 45^\circ]$
(blue). Training on this region and evaluating $\alpha_{\rm
  R}-$structures leads to ${\rm RMSE}(E) = 22.62$ kcal/mol, compared
with 0.51 kcal/mol when training a model on both wells on the
Ramachandran map. \\

\noindent
For the three tripeptides considered here, datasets were generated
following an established route allows stable MD
simulations. Considering usual metrics such as RMSE or MAE for
energies and/or forces is not sufficient for this purpose. An
important aspect in the present case is to include not only structural
coverage for the specific potential well (e.g. via NMS and soft
hydrogen MD simulations) but also to generate a conformationally
diverse ensemble, including all minima on the Ramachandran map and the
TSs connecting them. One route to this is to using sampling techniques
such as REMD which allow to more easily cross
barriers.\cite{sugita:1999}\\

\subsection{Data Sets for Chemical Reactions}
Computer-based modeling of chemical reactions is at the heart of
Chemistry. Describing bond breaking and bond formation requires
particular care in designing suitable data sets and using appropriate
quantum chemical methods. Capturing particular fragmentation products,
for example in unimolecular decomposition, necessitates the use of
large grids which can incur considerable computational cost. Also,
converging the quantum chemistry in the asymptotic region can be
challenging and particular care has to be taken that the reference
data is ``clean''. In the following, two different examples are
considered: one employing a NN-based PES and another one using a
RKHS-representation.\\

\noindent
{\it Data Sets for NN-Representations:} The Menshutkin
reaction\cite{Menschutkin1890a,Menschutkin1890} is an important methyl
transfer reaction that plays an essential role in chemistry ranging
from biochemical processes (histone methylation\cite{allfrey:1964},
methyltransferases\cite{Schubert2003,Schmidt2014}) to chemical
synthesis.\cite{arava2017strategies} Methyl-transfer reactions in
biological systems are catalyzed by methyltransferases for which the
most prominent enzymatic cofactor is $S$-adenosyl-L-methionine
(SAM).\cite{Schubert2003} SAM is derived from ATP by the enzyme
methionine synthase\cite{ding2015s} and serves as a regulator of a
variety of processes including DNA, tRNA, and rRNA methylation as well
as immune response.\cite{scavetta2000structure} Recently,
molecular-level details were also investigated using dynamics
simulations.\cite{fedorov:2022,snyder:2022,MM.mensh:2022,song:2023,anmol:2024,liu:2024,snyder:2026}\\

\noindent
This reaction is characterized by significant charge reorganization
along the reaction path: particularly the transition from neutral
reactants to charged ionic products. In such processes, the reaction
mechanisms in solution often differ fundamentally from those in the
gas phase.\cite{castejon:1999,warshel:1980,orr:2014} For example,
reaction rates can increase by orders of magnitude in polar media
relative to apolar environments. Capturing these environmental effects
and the long-range dissociation tails requires models that correctly
represent the asymptotic energetics without suffering from truncation
artifacts as the products separate.\\

\noindent
The primary challenge in the present case lies in properly capturing
its extended dissociation tail, which reaches a carbon-chlorine
separations up to $r_{\rm C-Cl} = 13.0$~\AA. In as much as the data
set needs to be tailored to the process of interest, internal
parameters for describing the ML-PES need to be adapted. PhysNet
models trained with default parameters and spatial cutoffs (e.g.,
$8.0$~\AA) suffer from severe artifacts. At these standard cutoffs,
the separating chloride ion drops outside the radial basis and Coulomb
terms.  This leads to an unphysical flattening of the potential
energy, a decrease in the magnitude of the atomic charge (from
$-0.91e$ at $4$~\AA\ to $-0.79e$ at $7.9$~\AA), and a drift in the
total charge during solvated molecular dynamics simulations,
ultimately resulting in numerical instability and simulation
failure.\\

\begin{figure}[h!]
  \centering
  \includegraphics[width=\textwidth]{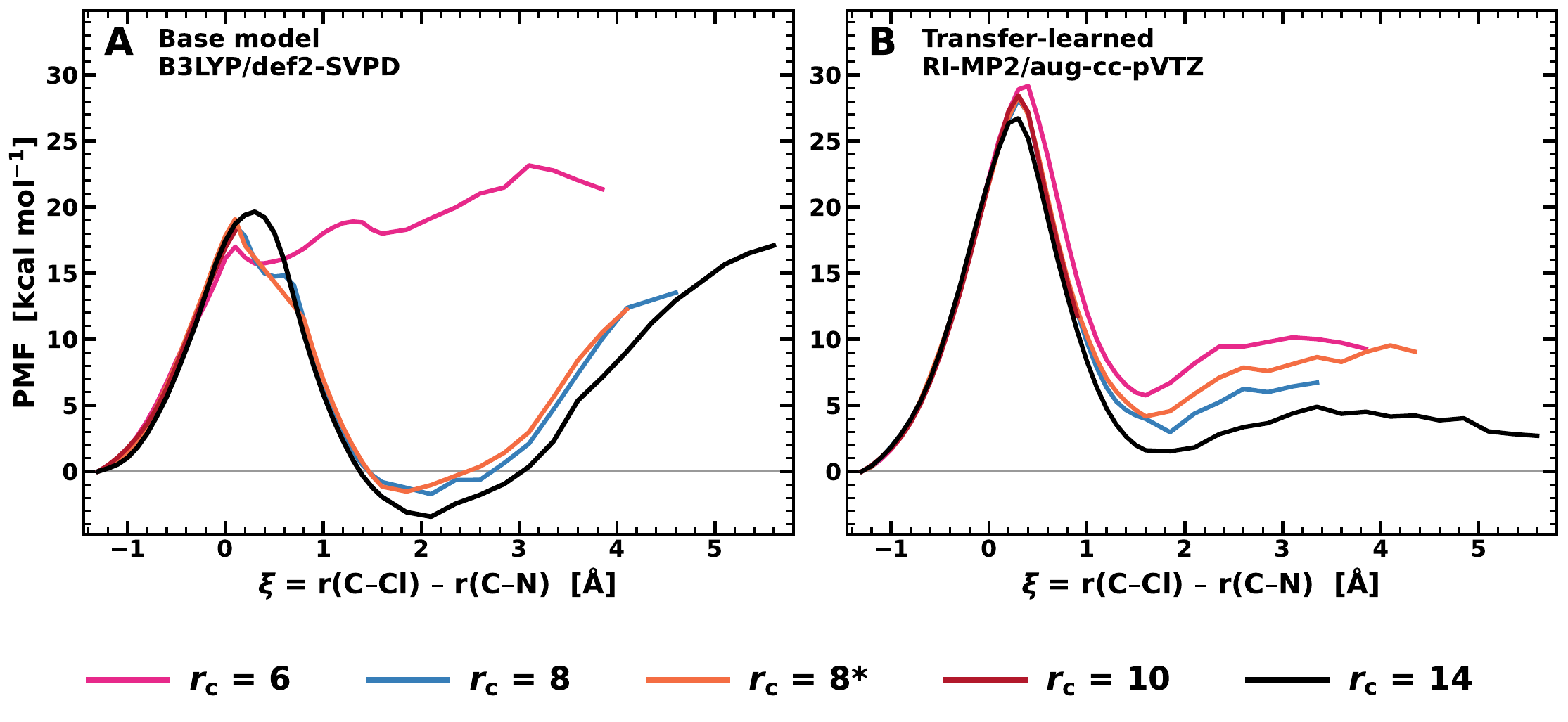}
  \caption{Free energy profiles in acetonitrile along $\xi$, for the
    base models (A) and after correction to RI-MP2/aug-cc-pVTZ
    (B). Here $8^{\ast}$ denotes the 8~\AA\ radial cutoff carrying the
    16--20~\AA\ electrostatic taper; the remaining models taper over
    ($r_{\mathrm{c}}$, $r_{\mathrm{c}}+2$)~\AA. The barrier is
    insensitive to range at both levels, whereas the accessible extent
    of $\xi$ is not: only $r_{\mathrm{c}} = 14$~\AA\ reaches the
    solvent-separated ion pair (SSIP) for $\xi > 5$ \AA\/ whereas for
    models with shorter cutoffs $G(\xi)$ terminates earlier than
    reaching the SSIP. The two levels differ in the depth of the
    product region rather than in the position of the barrier.}
  \label{fig:dd_acn}
\end{figure}

\noindent
Transfer learning
(TL)\cite{MM.tl:2021,MM.tl:2022,MM.tl:2024,MM.tl:2025} was used to
illustrate a way to generate and use data sets at sufficiently high
levels of theory for physically meaningful modeling of the
process. The base model was constructed at the B3LYP/def2-SVPD level
of theory which was then TL to the RI-MP2/[aug-cc-pvTZ+aug-cc-pvTZ/C]
level. PhysNet models were trained with an extended radial cutoff
($14.0$~\AA\/) and modified hyperparameters compared with standard
training. Transfer learning was restarted from the corrected Base
model weights using a reduced batch size of 8 (compared to 32 for the
Base model) over 5000 epochs, with loss weights distributed among
energy (1.0), forces (52.91), and dipoles (27.21).\\

\begin{table}[htbp]
  \centering
  \caption{Cutoff ladder for the base model at the B3LYP/def2-SVPD
    level of theory. All models share the training set, seed,
    architecture, optimiser and loss weights; only the radial cutoff
    $r_{\mathrm{c}}$ and the electrostatic taper window are
    varied. The last two columns report the plateau value of the
    validation objective and the corresponding validation energy
    error. Model 8* uses a longer taper than model 8.}
  \label{tab:cutoff_ladder}
  \begin{tabular}{l|ccrrr}
\hline
    Model & $r_{\mathrm{c}}$ (\AA) & Taper (\AA) & {Epochs} &
    {Objective} & {$\Delta E$ (kcal/mol)} \\
\hline
    $6$          & 6.0  & 6--8   & 2331 & 0.3243 & 1.65 \\
    $8$          & 8.0  & 8--10  & 3540 & 0.1394 & 0.68 \\
    $8^{\ast}$   & 8.0  & 16--20 & 4106 & 0.1741 & 0.61 \\
    $10$         & 10.0 & 10--12 & 3612 & 0.1068 & 0.19 \\
    $14$         & 14.0 & 14--16 & 5000 & 0.0971 & 0.04 \\
    \hline
  \end{tabular}
\end{table}

\noindent
Reference structures were generated from NMS at 300, 500, 700, and
1000 K for the monomer, dimer and reaction path. A total of 14800
structures comprised the total data set which was split into training,
validation and test structures. Five independent models were trained
with different treatment of the radial cutoffs, see
Table~\ref{tab:cutoff_ladder}. For the shortest cutoff, $r_{\rm c} =
6$ \AA\/, the training to reach a plateau in terms of the loss
function value required 2331 epochs and the final value of the loss
was 0.32, corresponding to a ${\rm RMSE}(E) = 1.65$
kcal/mol. Increasing the radial cutoff to 8.0, 10.0, and 14.0 \AA\/
yields progressively improved models, see Table
\ref{tab:cutoff_ladder} and Figure \ref{sifig:cutoff_parity}.\\

\begin{figure}[h!]
  \centering
  \includegraphics[width=\textwidth]{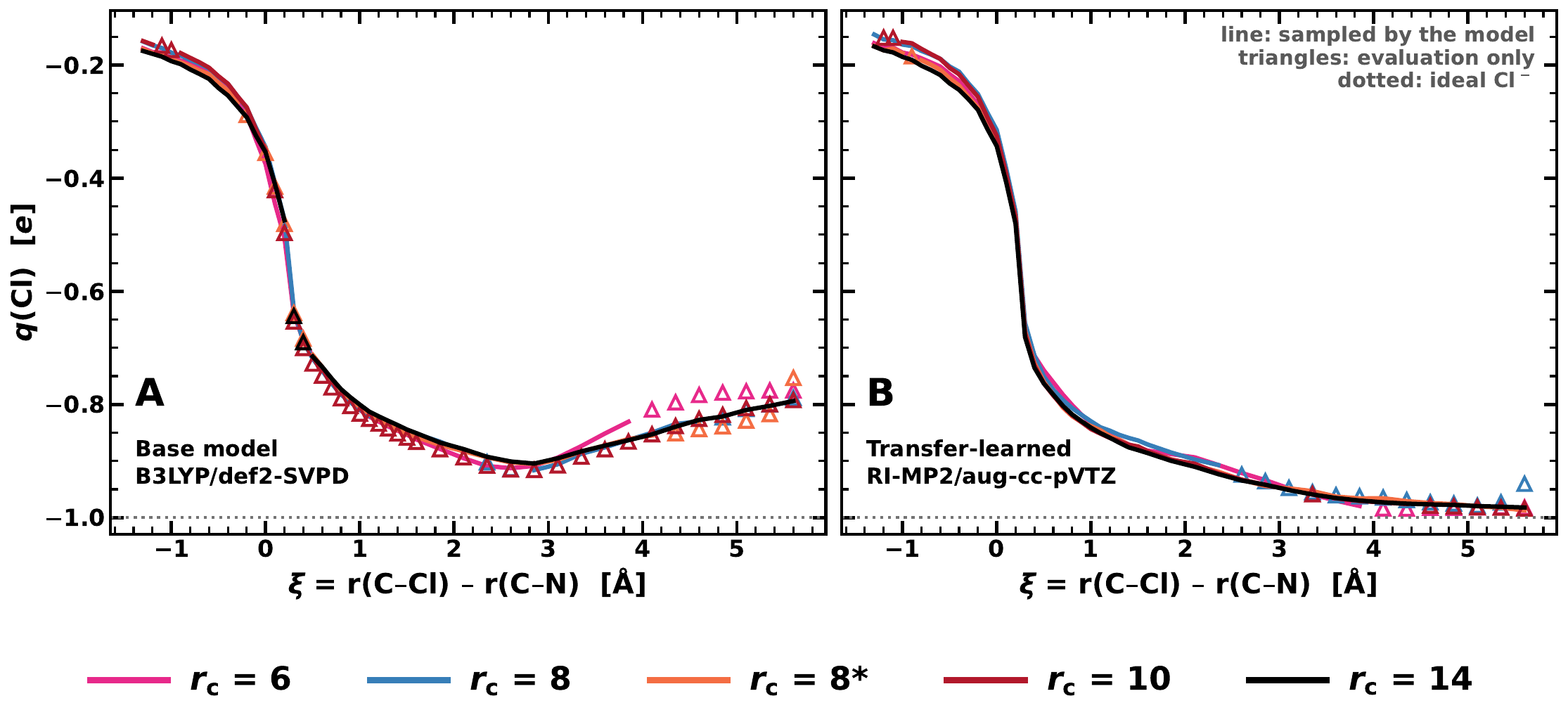}
  \caption{Chloride charge along $\xi$ for all ten models, evaluated
    on one shared set of configurations, for the base models (A) and
    after correction (B). Solid lines mark the region a model sampled
    itself; open triangles mark configurations it could evaluate but
    not generate. The charge is insensitive to the cutoff within
    either level. The corrected models descend monotonically towards
    the dotted ideal of $-1\,e$, whereas the base models reverse near
    $\xi = +2.8$~\AA\ and return to $-0.78\,e$, a deficit of $0.2\,e$
    that under-binds the separating ion pair.}
  \label{fig:dd_charge}
\end{figure}

\noindent
Umbrella sampling simulations were run for the reaction in
acetonitrile using all trained models from
Table~\ref{tab:cutoff_ladder}. With increasing $r_{\rm c}$ the
profiles gradually converge, see Figure \ref{fig:dd_acn}A. Notably,
with $r_{\rm c} = 6$ \AA\/ is physically meaningless. The minimum
energy at $\xi = 2$ \AA\/ corresponds to the contact ion pair (CIP)
which, however, does not dissociate anymore. Next, the improved
TL-model trained at the RI-MP2/AVTZ level of theory was used. In this
case, see Figure \ref{fig:dd_acn}B, the barrier height for the first
step lowers from $\sim 29$ kcal/mol to $\sim 27$ kcal/mol upon
increasing $r_{\rm c}$ but the shape of $G(\xi)$ remains physically
meaningful in all cases. More importantly, for larger values of $\xi$
both, the CIP and the SSIP appear along $G(\xi)$. An important
determinant for this improved performance is summarized in Figure
\ref{fig:dd_charge}. At the B3LYP level, see Figure
\ref{fig:dd_charge}A, the charge on the chloride atom decreases to
$q_{\rm Cl} \sim -0.9$ for $\xi = 3$ \AA\/ but increases again beyond
that, which is physically meaningless. A chemically more meaningful
behaviour is found when improving the quantum chemistry to the RI-MP2
level. In this case, see Figure \ref{fig:dd_charge}B, $q_{\rm Cl}$
monotonically approaches the value of $-1e$ which is the expected and
indicates formation of the solvent separated ion pair as the charge
becomes almost as isolated anion.\\

\noindent
{\it Data Sets for Reproducing Kernel Representations:} A+BC-type
reactions at high translational energy require global PESs in which
{\it all} bonds can form and break. Such situations arise, for
example, in combustion\cite{hanson:1974,lindackers:1991} and in
hypersonics.\cite{sarma:2000,walpot:2012,dsmc:2017} For such small
molecular systems exquisite accuracy is often required in representing
the quantum chemical reference data. One of the particular challenges
is to describe the overall energetics correctly in the asymptotic
region. This is, for example, the case for the O+O$_2$ reaction system
which involves ozone (O$_3$) as an intermediate.\\

\noindent
The sensitivity of kernel-based PES representations to the amount and
distribution of reference data has been investigated in several
studies of reactive molecular
systems.\cite{kolb2017representing,MM.rkhs:2017,wang2024high,liu2023gaussian}
Gaussian-process representations of the reactive SH$_2$ surface, for
example, showed that a comparatively small number of
electronic-structure points can reproduce the overall PES, whereas
considerably denser sampling is required to converge reaction
probabilities.\cite{kolb2017representing,liu2023gaussian} Global RKHS
representations have likewise been successfully constructed for
reactive systems such as N$_2$O, where more than 20'000 high-level
electronic-structure energies were used to describe multiple reaction
and dissociation channels and subsequently perform quasiclassical
trajectory simulations.\cite{MM.n2o:2020} These examples illustrate
that the construction of an accurate reactive PES depends not only on
the size of the reference data set, but also on how the available
points are distributed over the energetically and dynamically relevant
regions of configuration space.\\

\begin{figure}[h!]
    \centering
    \includegraphics[width=0.9\linewidth]{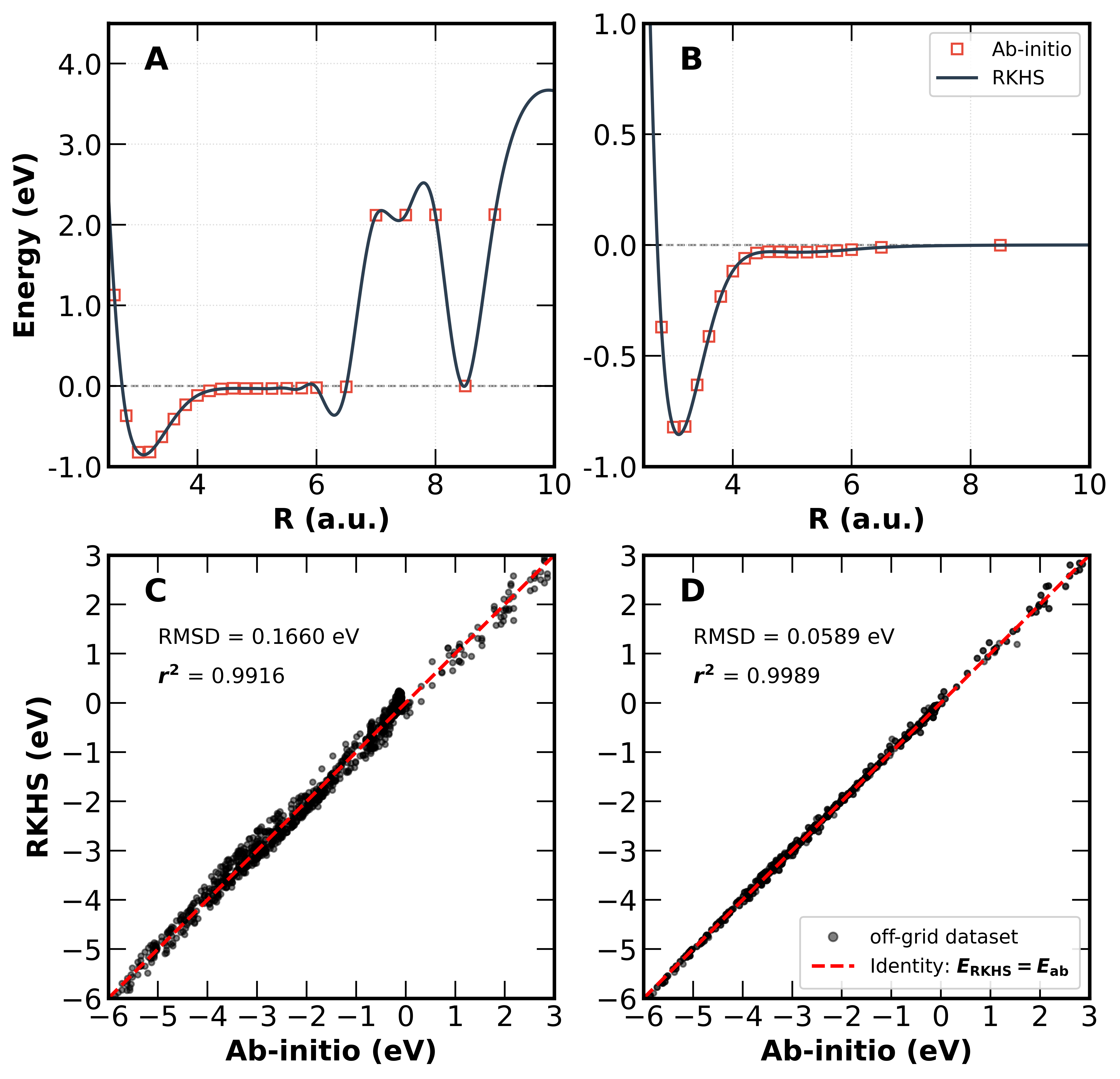}
\caption{Comparison of RKHS potential energy representations with
  \textit{ab initio} data for the $\mathrm{O}+\mathrm{O}_2$ system,
  computed at the MRCI+Q/aug-cc-pVQZ level of theory.\cite{MM.o3:2026}
  (A, B) One-dimensional cuts along $R$ using all available \textit{ab
    initio} points and a selected subset, respectively.  Red open
  squares denote \textit{ab initio} energies, and solid curves show
  the RKHS interpolations. Horizontal dashed lines indicate zero
  energy.  (C, D) Comparison of RKHS predictions with energies from
  the off-grid \textit{ab initio} dataset for the fits constructed
  using all points and the selected subset, respectively.  Red dashed
  lines indicate perfect agreement, $E_{\mathrm{RKHS}} =
  E_{\mathrm{ab}}$.}
\label{fig:rkhs_o3}
\end{figure}

\noindent
The influence of reference-data quality on the resulting kernel-based
representation is illustrated for the O+O$_2$ system in
Figure~\ref{fig:rkhs_o3}. The RKHS constructed from the original
\textit{ab initio} data set, shown in Figure~\ref{fig:rkhs_o3}A,
exhibits pronounced oscillations and unphysical energy variations at
large intermolecular separations, preventing a smooth approach to the
expected asymptotic limit. These features highlight the sensitivity of
kernel-based representations to the quality and energetic consistency
of the reference data, particularly in the long-range region. By
restricting the data set to a selected energy range, as shown in
Figure~\ref{fig:rkhs_o3}B, these artifacts are substantially reduced,
yielding a smoother representation that preserves the potential well
and approaches the correct dissociation limit. The improvement is
further supported by the off-grid validation shown in
Figures~\ref{fig:rkhs_o3}C and D, where the RMSD decreases from 0.1660
to 0.0589 eV and $r^2$ increases from 0.9916 to 0.9989. This
comparison demonstrates that the inclusion of additional reference
points does not necessarily improve the quality of a global PES,
particularly when they introduce inconsistencies in the long-range
behavior. Instead, an appropriate selection of physically consistent
reference data is essential for obtaining an accurate and reliable
kernel-based representation.\\

\noindent
Additional difficulties can arise in the asymptotic regions of a PES,
where subsets of {\it ab initio points} may approach different
dissociation limits because of electronic-structure convergence
problems or numerical artifacts. If the correct asymptotic behavior is
evident from reliable data, the affected region can be reconstructed
by fitting the well-behaved points to an appropriate analytical form,
such as a Morse function, and replacing or extrapolating inconsistent
values. Isolated anomalous points are less amenable to systematic
correction and should preferably be recomputed or replaced from
evaluating an empirical fit. Regions with rapidly varying potentials,
such as steep repulsive walls, narrow wells, or barriers, require
particularly dense sampling. If neighboring reference configurations
are too widely spaced, local features may be smoothed, shifted, or
reproduced with incorrect depths or heights. Additional intermediate
geometries should therefore be introduced where needed to ensure that
the fitted representation captures both the global energetics and the
local topology relevant to the dynamics.

\subsection{Data Sets for Condensed Phase Simulations}
A central challenge in constructing ML-based PESs for condensed phase
simulations is the cost and coverage of the underlying reference
data. The cost of first-principles calculations limits the accuracy of
the reference method, the size of the systems and the extent of
configurational sampling achievable within a given computational
budget.\cite{kulichenko:2024} Consequently, many widely used
ML-datasets emphasize chemical diversity rather than explicit
condensed-phase sampling. For example, ANI-1\cite{smith2017ani1}
contains approximately 17.2 million molecular conformations from $\sim
58'000$ molecules evaluated at the $\omega$B97X/6-31G(d) level, while
ANI-2x/\cite{devereux2020ani2x} extends the chemical coverage to H, C,
N, O, S, F, and Cl. Similarly, MACE-OFF\cite{kovacs2025mace} is
trained predominantly on molecular configurations, dimers, larger
QMugs molecules, solvated molecular structures, and finite water
clusters.\\

\begin{figure}[h!]
\centering
\includegraphics[width=1.0\textwidth]{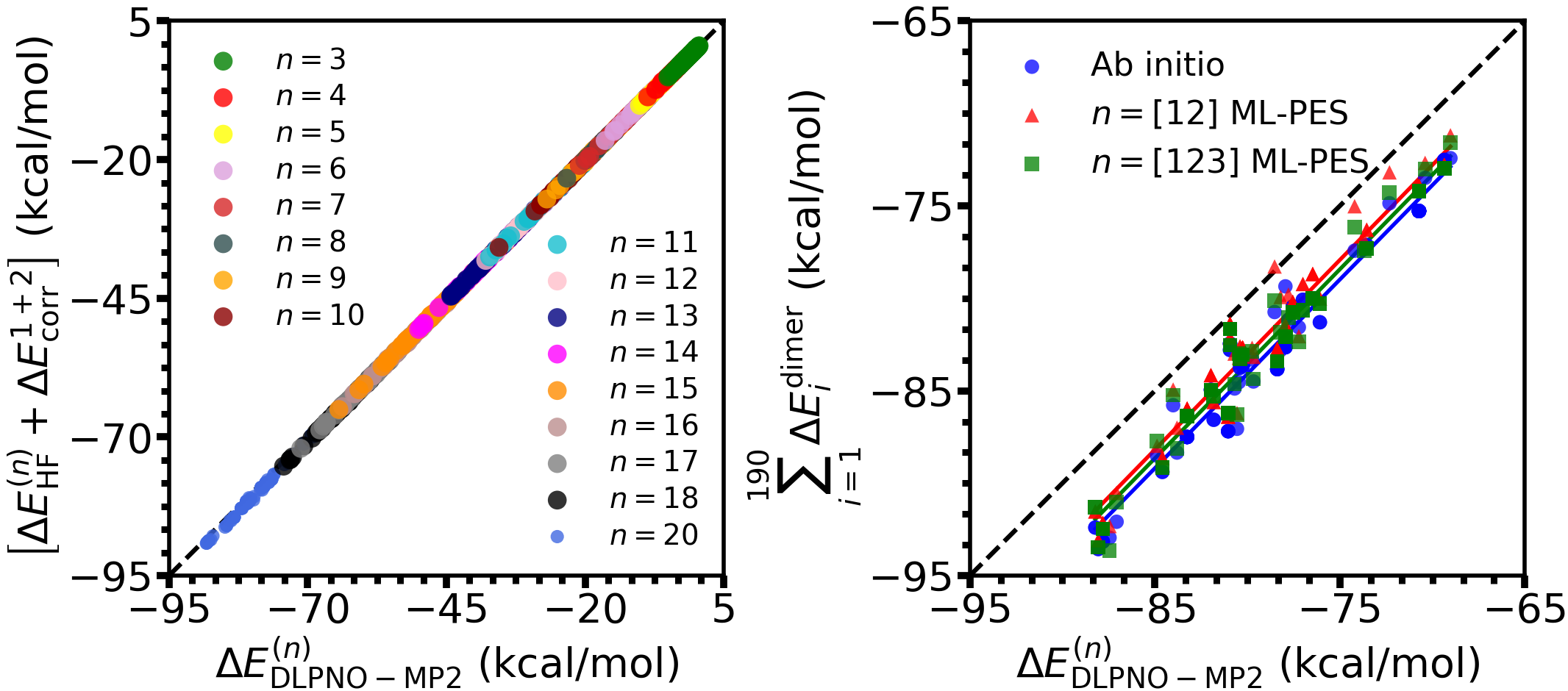}  
\caption{Panel A: Correlation between explicit DLPNO-MP2 and a
  ``Hartree-Fock plus correlation'' treatment\cite{sotiris:2026} for
  acetone$_N$ clusters with $N=3$ to $N=20$. For each cluster size,
  100 cluster structures were selected and the total cluster
  interaction energy was determined together with $[\Delta
    E_{\mathrm{HF}}^{(n)}+ \Delta E_{\mathrm{corr}}^{(1+2)}]$ and
  $\Delta E_{\mathrm{corr}}^{(1+2)}$ includes monomer correlation
  energies and two-body correlation increments. All calculations were
  carried out using ORCA\cite{ORCA,ORCA5} at the DLPNO-MP2/aug-cc-pVTZ
  level of theory. See also Table \ref{sitab:cluster_metrics} for
  numerical values. Panel B: Full-cluster interaction energies
  compared with the summed dimer interaction energies for 100 acetone
  20-mers. Blue, red, and green symbols represent {\it ab initio},
  [12] ML-PES, and [123] ML-PES results (see text for
  explanations). statistical performances are RMSE/MAE values of
  4.21/4.05, 3.23/3.02, and 3.67/3.50 kcal/mol, respectively. Solid
  lines show least-squares fits; the dashed line indicates 1:1
  agreement.}
\label{fig:kc_n1} 
\end{figure}

\noindent
For ML-PESs intended for condensed phase simulation, the reference
data should be constructed from configurations representative of the
condensed-phase ensemble itself. A potential pitfall in such sampling
arises from lack of conformational and configurational coverage,
whereby relevant intermolecular separations, relative orientations, or
high-energy close-contact configurations may be poorly represented in
the training data. Such shortcomings can, a priori, be identified and
mitigated through systematic analysis of the sampled configurational
space, for example by monitoring distributions of intermolecular
distances or using active-learning and enhanced-sampling strategies to
enrich sparsely represented regions.\cite{MM.explicit:2026} \\

\noindent
A practical alternative is a hybrid ML/MM approach, in which
intermolecular interactions are decomposed into a short-range
contribution described by a machine-learned potential energy surface
(ML-PES) and a long-range contribution treated explicitly using
electrostatic interactions, as in conventional molecular mechanics
force fields.\cite{MM.explicit:2026} This decomposition reduces the
need for extensive high-level ab initio calculations on large
molecular clusters while retaining a quantum-mechanically informed
description of short-range intermolecular interactions that are
particularly challenging to capture with empirical
models. Furthermore, representing the short-range interactions in
terms of molecular pairs allows the relevant two-body configurational
space to be systematically characterized through intermolecular
separations and relative molecular orientations.\\

\noindent
Generating quantum-chemical reference data for molecular clusters
representative of condensed-phase environments can become
prohibitively expensive, particularly when high levels of electronic
structure theory are required. For example, routine calculation of
cluster energies (without forces) for the water tetramer (H$_2$O)$_4$
at the CCSD(T) level of theory using large basis sets is already a
major undertaking,\cite{bowman:2021} and increasing the cluster size
further makes this level of theory unfeasible for generating reference
data for ML-PESs. Recently,\cite{sotiris:2026} an alternative route
has been proposed which separates the total energy of a cluster
according to
\begin{equation}
E_{\mathrm{bind}}^{\mathrm{MP2}}
=
E_{\mathrm{bind}}^{\mathrm{HF}}
+
\Delta E_{\mathrm{bind}}^{\mathrm{corr}}
\end{equation}
with MP2 as the correlated method and
\begin{equation}
\Delta E_{\mathrm{bind}}^{\mathrm{corr}}
\approx
\sum_i \Delta E_i^{(1)}
+
\sum_{i<j} \Delta E_{ij}^{(2)}.
\end{equation}

\noindent
Since the total cluster energy is only required from an HF calculation
and 1- and 2-body energies from MP2 or other correlated methods can be
computed for typical small molecules, this provides a feasible route
to generate high-quality reference data sets for considerably larger
clusters. Here, this approach was applied to acetone$_n$ with $n \in
\{3, 4, \dots, 20\}$ at the DLPNO-MP2-aug-pVDZ level of theory. Figure
\ref{fig:kc_n1}A and Table \ref{sitab:cluster_metrics} show that such
a decomposition yields total cluster interaction energies to within 1
kcal/mol for all cluster sizes considered. Hence, this approximation
enables bottom-up approaches, including hybrid ML/MM potentials
trained on dimers or trimers at high-level of theory, to be
benchmarked against reference interaction energies for larger $n$-mer
clusters.\\

\noindent
The explicit two-body ML-PES[12], trained on 2000 monomer and 19000
dimer data calculated at the DLPNO-MP2 level of theory, was evaluated
by comparing the summed dimer interaction energies $S =
\sum\limits_{i=1}^{190} \Delta E_i^{(\mathrm{dimer})}$ with the 100
full-cluster interaction energies $\Delta E_i^{(20)}$. The summed
\textit{ab initio} dimer energies yield an RMSE/MAE of 4.21/4.05
kcal/mol, while ML-PES [12] yields 3.23/3.02 kcal/mol. Adding the 100
trimer interaction energies to the training set of the ML-PES[12]
model was further explored. This yields the ML-PES[123] model which
includes contributions from 3-body interactions implicitly. The
performance of this ML-PES[123] model on the same cluster structures
(green squares in Figure \ref{fig:kc_n1}B) indicates that it is on par
but not better than ML-PES[12]. This is expected because only
explicitly including 3-body interactions will further improve the
model.\\

\subsection{Generalizations and Extension of Chemical Space}
So far ML-PESs for individual chemical systems were discussed in the
present work.  While such models can be highly accurate, they are not
applicable to even the slightest changes in their chemistry, e.g.,
replacing H$\leftrightarrow$F. Such generalizations are possible
within the framework of "foundational models",\cite{review.fm:2025}
including M3GNet,\cite{m3gnet:2022} CHGNet,\cite{chgnet:2023}
PFP,\cite{pfp:2022} and eqV2.\cite{eqv2:2024,eqv2_2:2024} They aim at covering
wide ranges of chemical systems and are often designed for specific
chemical properties. For example, while eqV2 was developed for
structure relaxation, M3GNet targets MD simulations of small
molecules, metal clusters and metal oxides adsorbed on metal
surfaces.\cite{yang.mlff:2025} Such models are typically based on
large dataset sizes ($\sim 10^6-10^8$ structures) and feature errors
in the range of $\sim$ 1 kcal mol$^{-1}$ atom$^{-1}$.\\

\noindent
One possibility to extending the applicability of an ML-PES to
chemically related compounds is to retrain an existing, specialized
model using additional reference data from these compounds. This was
previously explored for the $\beta$-dicarbonyl compounds
malonaldehyde, acetoacetaldehyde, and acetylacetone.\cite{MM.ht:2020}
Here, this is done for a series of chemically related {\it
  anti-}Criegee-intermediates with formula CF$_n$H$_{3-n}$CHOO
$\forall n\in\{0,1,2,3\}$. The ultimate goal is to follow unimolecular
decomposition of these reactive intermediates relevant to atmospheric
chemistry. The full reaction pathway for the unimolecular
decomposition, and therefore the anti-CI to dioxirane transition, has
been well studied for CF$_3$CHOO \cite{MM.cf3choo:2026} and
CH$_3$CHOO. \cite{MM.ch3choo:2026} In the following, the dependence of
model performance using different numbers of additional data for
CF$_2$HCHOO and CFH$_2$CHOO for augmenting a base dataset, containing
CF$_3$CHOO and CH$_3$CHOO, to reach an intended chemical accuracy is
assessed. For CF$_2$HCHOO and CFH$_2$CHOO, the overall dataset can be
generated using MD simulations, NMS, random sampling, or a combination
of the same, with subsampling carried out using farthest point
sampling (FPS).\cite{fps:1985,fps:1997,fps:2026} An evaluation of the
models on test set metrics (e.g. energy), molecular properties
(e.g. vibrational spectroscopy), and ensemble properties (e.g.
thermodynamics and kinetics) allows benchmarking the minimal dataset
required for a given chemical accuracy.\\

\begin{figure}[h!]
    \centering
    \includegraphics[width=\linewidth]{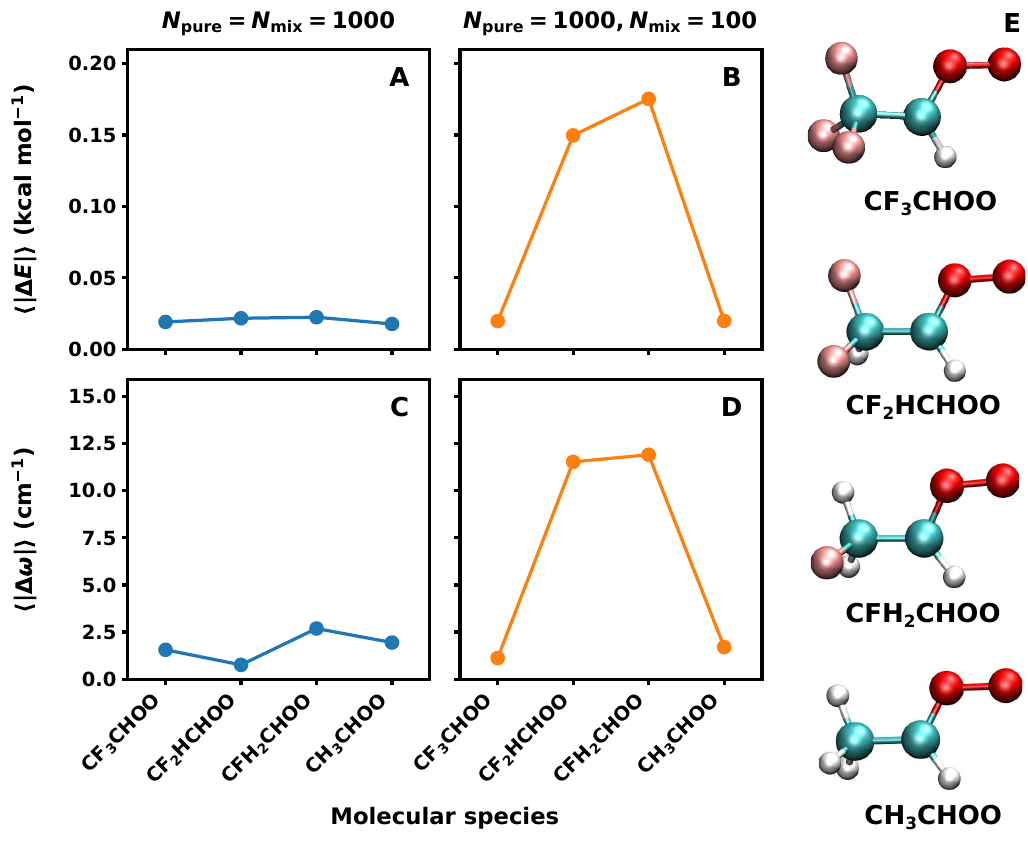}
    \caption{Performance of PhysNet on energy (panels A and B) and
      frequencies (panels C and D) for mixed dataset. In panels A and
      C, 1000 structures for each of the systems were considered in
      the dataset, while in panels B and D, 1000 structures for each
      pure system (CH$_3$CHOO and CF$_3$CHOO) and 100 structures for
      each mixed system (CFH$_2$CHOO and CF$_2$HCHOO) were
      considered. Both models were trained for $10^6$ steps. Panel E
      shows the four chemical systems studied here.}
    \label{fig:mix-dataset}
\end{figure}

\noindent
Figure \ref{fig:mix-dataset} presents such an example. In this case,
the region around the {\it anti}-CI intermediate is trained with
PhysNet, in which $N_{\rm pure}$ and $N_{\rm mix}$ structures are
considered for each ``pure'' (CH$_3$CHOO and CF$_3$CHOO) and ``mixed''
(CFH$_2$CHOO and CF$_2$HCHOO) system, respectively. Therefore, a
dataset contains $2N_{\rm pure}+2N_{\rm mix}$ reference structures in
total, where for each species, $N_{\rm pure}$ or $N_{\rm mix}$
structures are selected from a pool of 4000 structures sampled with
XTB MD simulations using the atomic simulation environment (ASE).
\cite{ase:2017,xtb.grimme:2019,xtb.grimme:2021} The system was
evaluated on the MAE$(E)$ of energy for the test set and the
MAE$(\omega)$ of harmonic frequencies. In panels A and C ($N_{\rm
  pure}=N_{\rm mix}=1000$), it can be observed that the performance
for both metrics is comparable for both pure and mixed
systems. However, with $N_{\rm mix} = 100$ while keeping $N_{\rm
  pure}=1000$, model accuracy is somewhat reduced accuracy for both
energy and frequencies; see panels B and D. Therefore, there exists an
optimal ratio $N_{\rm mix} \le N_{\rm pure}$ such that a given
chemical accuracy in energy and frequency can be achieved.\\

\subsection{Hybrid Data Sets and Mixed Electronic Structure}
The construction of a global machine-learned potential energy surface
(ML-PES) for a reactive system presents two challenges. First,
constructing a full-dimensional reactive PES already for an 8-atom
molecular system can require on the order of $10^5$ molecular
configurations. Computing reference data at sufficiently high levels
of quantum chemical theory - e.g. CASPT2 or CCSD(T) - becomes very
prohibitive or even impossible.\cite{MM.criegee:2021} Secondly, the
electronic character of the relevant species along a reaction path can
change substantially, such that different regions in configuration
space benefit from using specific quantum chemical methods to best
describe the local electronic structure. These two challenges motivate
the construction of a mixed electronic-structure data set in which the
level of theory is adapted to the chemical character of individual
configurations.\\

\noindent
The unimolecular decomposition of {\it syn}-CH$_3$CHOO provides a
representative example of this situation. The reaction proceeds
through an initial intramolecular hydrogen-transfer step, in which a
hydrogen atom is transferred from the carbon atom to the terminal
oxygen atom to form CH$_2$CHOOH, followed by O--O bond cleavage and
dissociation into CH$_2$CHO + OH.\cite{yin2017does,MM.criegee:2024}
Analysis of typical indicators for single- versus multi-reference (SR
vs. MR) character such as the $T_1-$amplitude indicates that the first
step is predominantly SR in character. On the other hand, the O--O
bond dissociation develops increasing MR-character as the O--O bond is
stretched. Thus, the different regions of the reaction require
different electronic-structure treatments, with CCSD(T) being
appropriate for the predominantly single-reference hydrogen-transfer
region and a multi-reference method such as CASPT2 being required as
the O--O bond dissociation proceeds.\\

\begin{figure}[h]
    \centering
    \includegraphics[width=0.9\linewidth]{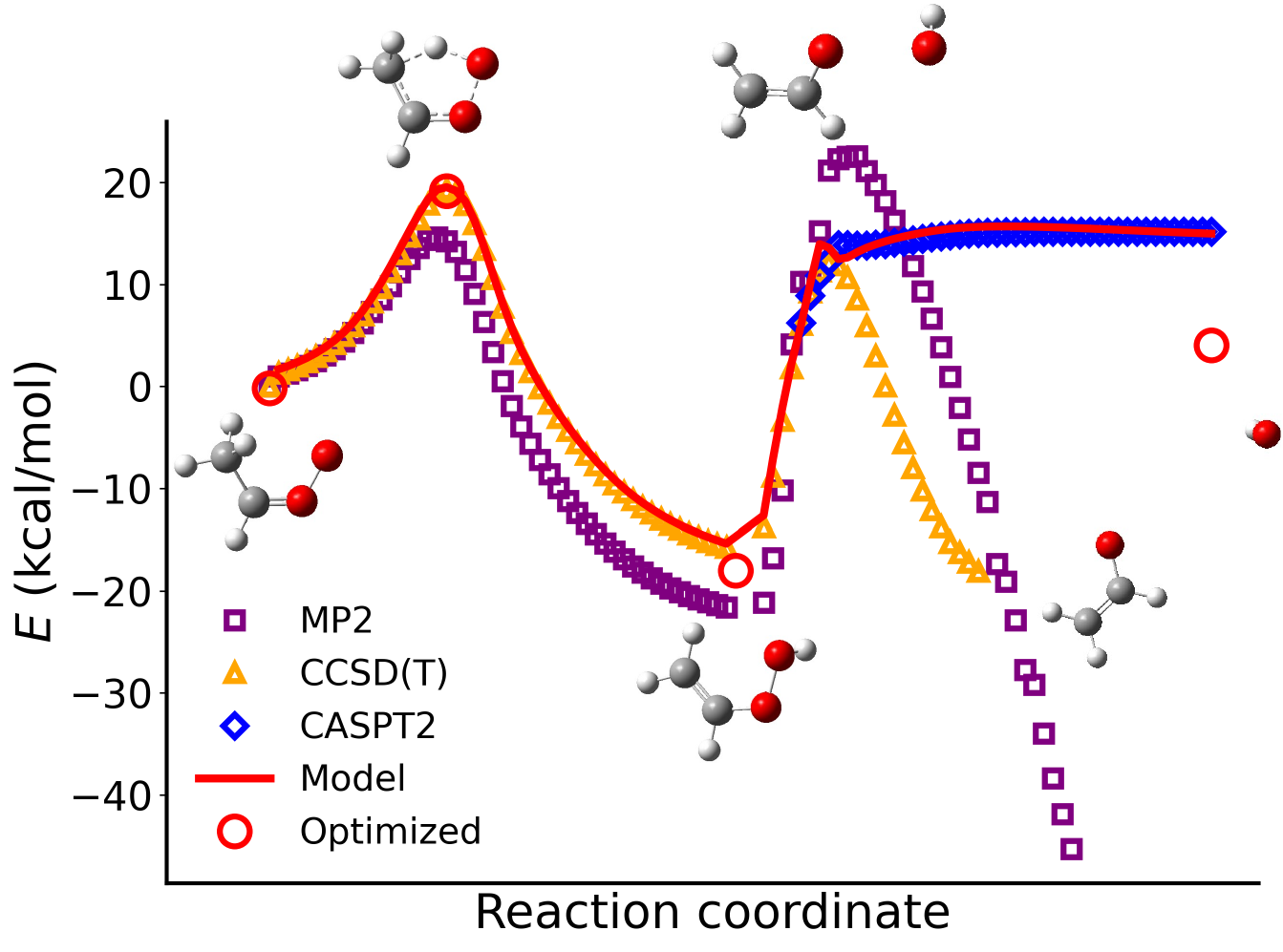}
    \caption{1D cut Potential energy profile along the reaction
      coordinate for Criegee decomposition. The left-hand side comes
      from the IRC calculation, whereas the right-hand side comes from
      the scan calculation. The mixed PhysNet model is shown as a red
      line, while the \textit{ab initio} energies obtained at the MP2,
      CCSD(T), and CASPT2 levels are represented by purple squares,
      orange triangles, and blue diamonds, respectively. Red open
      circles indicate the energies of optimized reactant,
      transition-state, and product structures, as well as the
      CH\(_2\)CHO + OH asymptotic channel. }
    \label{fig:irc_mix}
\end{figure}

\noindent
Figure \ref{fig:irc_mix} compares the reaction pathway predicted by a
mixed PhysNet model with the available \textit{ab initio}
energies. The CCSD(T) and CASPT2 calculations provide reference
energies for different regions of the pathway, reflecting the
different electronic-structure requirements of the hydrogen-transfer
and O--O dissociation processes, respectively. The comparison
therefore provides a direct assessment of whether the mixed-level
training strategy yields a consistent description of the reaction
pathway across these regions. In particular, the agreement between the
model and the corresponding reference energies, together with the
profile connecting the reactant, transition state, and dissociation
region, is important for evaluating the reliability of the resulting
ML-PES.\\

\noindent
In the present work, an MP2-based data set is augmented through
transfer learning, with approximately 20\% of the configurations
selected for higher-level calculations.\cite{MM.tl:2021} The O--O
distance is used as a practical criterion for selecting the
electronic-structure method: configurations with $r_{\rm OO} \leq 2$
\AA\/ are evaluated at the CCSD(T) level, whereas configurations with
$r_{\rm OO} > 2$ \AA\/ are evaluated using CASPT2. This partitioning
is motivated by the predominantly single-reference character of the
shorter-bond region and the increasing multireference character
associated with O--O bond dissociation, consistent with previous
studies of the related HCO--OH
system.\cite{MM.criegee:2025,MM.criegee:2026} The resulting data set
combines MP2, CCSD(T), and CASPT2 energies, limiting the number of
computationally expensive higher-level calculations while accounting
for the changing electronic character along the reaction pathway.\\

\section{Discussion and Outlook}
With computational resources becoming increasingly affordable and
machine-learned potential energy surfaces (ML-PESs) and interatomic
potentials (MLIPs) approaching DFT-level accuracy at a fraction of the
computational cost, it is tempting to assume that virtually any
problem in computational chemistry can, in principle, be addressed
through brute-force scaling. Following this line of reasoning, one
would simply generate more reference data, train increasingly large
models, and repeat the process until the desired accuracy is
achieved. However, increasing the volume of training data does not
necessarily lead to better models, where ``better'' may refer to
higher accuracy, improved transferability, greater expressivity, or
computational efficiency. Moreover, the ability to generate massive
DFT-based reference datasets and train models of virtually
unrestricted size remains largely confined to a small number of
research groups with access to dedicated high-performance computing
infrastructure, increasingly provided by major technology companies.\\

\noindent
It thus remains an open quest, how "better models" can be built
routinely. Following the logic of the present work, there are at least
three different aspects, which may also be combined:
\begin{itemize}
  \item \textbf{Numerical accuracy:} low energy and force errors on a held-out
        test set.
  \item \textbf{Generalizability:} reliable predictions for configurations,
        compositions or chemistries that were not part of the training set.
  \item \textbf{Stability:} physically sensible, long-time, stable and energy conserving MD trajectories without artifacts.
\end{itemize}

\noindent
As was demonstrated here (see the tripeptide models), low energy/force
errors on a test set do not guarantee stable MD simulations. Earlier
benchmark studies have also shown that models with low errors in
predicted energies and forces do not necessarily translate into
accurate or stable MD simulations. This highlights the need to
evaluate machine-learned force fields using physically meaningful
dynamical and thermodynamic observables rather than conventional
test-set metrics alone.\cite{fu:2022} A random test split drawn from
the same distribution as the training data therefore says little about
how a model behaves in regions that matter chemically: transition
states, defects, interfaces, or structures corresponding to "rare
events", to name a few.\\

\noindent
To illustrate the interplay between "data set size" and "model
quality", it is instructive to consider the ANI family of ML-PESs. The
original ANI-1 data set contained $\sim 20$ million
conformations~\cite{smith:2017,smith2017ani1}.  Its successor, ANI-1x,
was built by active learning (``less is more''~\cite{smith2018less})
and used only a fraction of that amount of data (about 5 million DFT
calculations~\cite{smith:2020}), yet it was more accurate and
transferable. Similarly, modern equivariant architectures such as
NequIP~\cite{Batzner2022NequIP} and MACE~\cite{Batatia2022MACE} reach
chemical accuracy on small-molecule benchmarks with hundreds,
sometimes only tens, of training
structures~\cite{Batzner2022NequIP,kovacs:2023}. What counts is which
configurations are included, not how many.\\

\noindent
At the other end of the scale are foundation
models~\cite{review.fm:2025} trained on huge data sets: roughly 1.5
million structures in MPtrj~\cite{chgnet:2023,gabor:2025}, over 100
million DFT calculations in Meta's OMat24~\cite{eqv2:2024, eqv2_2:2024} and
OMol25~\cite{levine:2025}, the latter costing on the order of billions
of CPU core-hours. The resulting pre-trained models are, however,
freely available and serve as valuable starting points to be
fine-tuned to a specific system or to a higher level of theory with
only a small number of additional reference
calculations~\cite{MM.tl:2021,MM.tl:2022,deng:2025}, or used to
generate training data for smaller, faster system-specific models. On
the other hand, only few research groups could generate such
data. They also inherit the limitations of their reference method
(functional, basis set, spin treatment). Their average errors are
indeed impressive: about 20~meV/atom for formation energies with
models trained on OMat24~\cite{eqv2:2024, eqv2_2:2024}, and total-energy errors of
about 1--2~kcal/mol for molecules with compositions not seen in
training for models trained on OMol25~\cite{levine:2025}. Such
averages, however, can hide systematic failures: universal potentials
trained on MPtrj consistently underestimate energies and forces for
surfaces, defects, migration barriers and phonons, because their
training data are biased towards near-equilibrium
structures~\cite{deng:2025} Unless a trained chemist checks the
model's predictions for the system and property of interest, for
example against reference calculations or experiment or check if the
structures and produced MD simulations are meaningful such limitations
remain hidden behind low average errors.\\

\noindent
In the context of the present work, every successful model needed
assessments based on chemical understanding: choosing a reference
level of theory adequate for the problem; knowing which configurations
(reactive events, high-temperature distortions, solvent shells,
charged or open-shell states) must be sampled; recognising when a
``stable'' trajectory is chemically wrong; and deciding which
observables (diffusion coefficients, radial distribution functions,
reaction barriers, spectra) actually validate a model.\\

\noindent
The approach which was discussed here follows such a philosophy. For
the tripeptides, the final models were trained on smaller subsets of
chosen structures. The configurations were selected using chemically
informed sampling strategies, rather than relying solely on extensive,
untargeted data generation. Such an approach ultimately allows to run
stable and energy-conserving MD trajectories on the nanosecond time
scale. In the present case and with the hardware available to us,
training times were on the order of 5 to 10 GPU-hours, which is within
reach of typical computational and/or experimental research
groups. For "wet lab chemists", the message is simple: a modest,
well-designed data set built from chemical insight can provide
accurate and useful models do address practical problems. Chemical
understanding and the ability to apply chemical concepts to specific
problems therefore remain an essential human asset for the successful
use of data-driven and data-centric approaches in chemistry and
biochemistry.\\

\noindent
The status of machine learning-based applications to develop energy
functions for molecular simulations is reminiscent of the increasing
adoption of density functional theory in molecular chemistry during
the 1990s and early 2000s.\cite{head:2017} Improvements in
exchange-correlation functionals, efficient implementations, and
increasingly accessible quantum chemistry software helped transform
DFT from a specialised computational method into a routine tool used
to support experimental research. With hybrid
functionals~\cite{becke:1993} and user-friendly program packages
becoming more abundant and available without having to pay for the
license, DFT moved from a specialist method to a routine tool that
experimental chemists now use with confidence to support their
work.\cite{bursch:2022} This confidence did not come from the method
being foolproof and being "flawless", but from accumulated,
community-based knowledge of their suitability and applicability. In
other words, the scientist practicing and using DFT calculations
learned to understand under what circumstances the methodology yielded
trustworthy results.\cite{cohen:2008} This included, for example,
particular combinations of the functional and basis set to choose {\it
  for a given problem}. Consequently, knowledge also accumulated about
cases for which DFT was likely to fail. Equally importantly, knowledge
accumulated about cases in which DFT was likely to fail or yield
insufficiently accurate results.\\

\noindent
ML-PESs that are developed at present are at a comparable stage. They
could become an everyday tool for every (organic) chemist, but only if
the same kind of chemical judgment is built up around them. In one
respect, this judgment is particularly important for ML-PESs:
DFT-functionals are generally believed to be applicable to a wide range
of molecular systems without system-specific retraining, whereas the
reliability of an ML-PES depends critically on the chemical
environments and configurations present in its training
data. Consequently, depending on the application in mind its domain of
validity must be carefully assessed, and additional training data or
model refinement may be required for addressing new
problems.\cite{huang:2023} Guidance through chemical insight and
understanding is useful and probably indispensable for this step.\\

\section*{Data Availability}
The codes and data for the present study are available from
\url{https://github.com/MMunibas/datasets} upon publication.\\

\section*{Acknowledgment}
The authors gratefully acknowledge financial support from the Swiss
National Science Foundation through grants $200020\_219779$ (MM),
$200021\_215088$ (MM), and the University of Basel (MM).\\

\renewcommand{\thepage}{S\arabic{page}}
\renewcommand{\thetable}{S\arabic{table}}
\renewcommand{\thefigure}{S\arabic{figure}}
\renewcommand{\theequation}{S\arabic{equation}}
\renewcommand{\thesection}{S\arabic{section}} 
\setcounter{figure}{0}  
\setcounter{section}{0}  
\setcounter{table}{0}
\setcounter{page}{1}

\section*{Supporting Material: On Data Sets for Machine-Learned Energy Functions}

\section{Additional Figures}

\begin{table}[h!]
    \centering
    \caption{RMSE and MAE (in brackets) for energy (kcal/mol),
      force (kcal/mol$\times$\AA), and dipole moment (Debye)
      values for the three tripeptides (cAAA, AFA, and AMA) using
      different PhysNet models. Evaluation is performed on
        the corresponding common test set generated for each
        tripeptide.}
    \label{sitab:ml_performance_commonset}
    \begin{tabular}{llccc}
        \hline
        Tripeptide & Model & Energy & Force & Dipole Moment \\
        \hline
        \multirow{3}{*}{cAAA}
        & S-full & 0.68 (0.44) & 0.98 (0.64) & 0.08 (0.06) \\
        & S-75 & 0.59 (0.40) & 0.99 (0.65)  & 0.09 (0.07) \\
        & S-50 & 1.27 (0.81) & 1.58 (1.07) & 0.13 (0.10) \\
        \hline
        \multirow{3}{*}{AFA}
        & S-full & 0.50 (0.37) & 0.88 (0.63) & 0.08 (0.07) \\
        & S-75 & 0.59 (0.46) & 1.02 (0.74) & 0.09 (0.07) \\
        & S-50 & 0.46 (0.35) & 0.87 (0.61) & 0.08 (0.07) \\
        \hline
        \multirow{3}{*}{AMA}
        & S-full & 0.23 (0.17) & 0.38 (0.27) & 0.05 (0.04) \\
        & S-75 & 0.26 (0.19) & 0.42 (0.29) & 0.04 (0.03) \\
        & S-50 & 0.39 (0.29) & 0.58 (0.41) & 0.70 (0.05) \\
        \hline
    \end{tabular}
\end{table}

\begin{figure}[htbp]
  \centering
  \includegraphics[width=\textwidth]{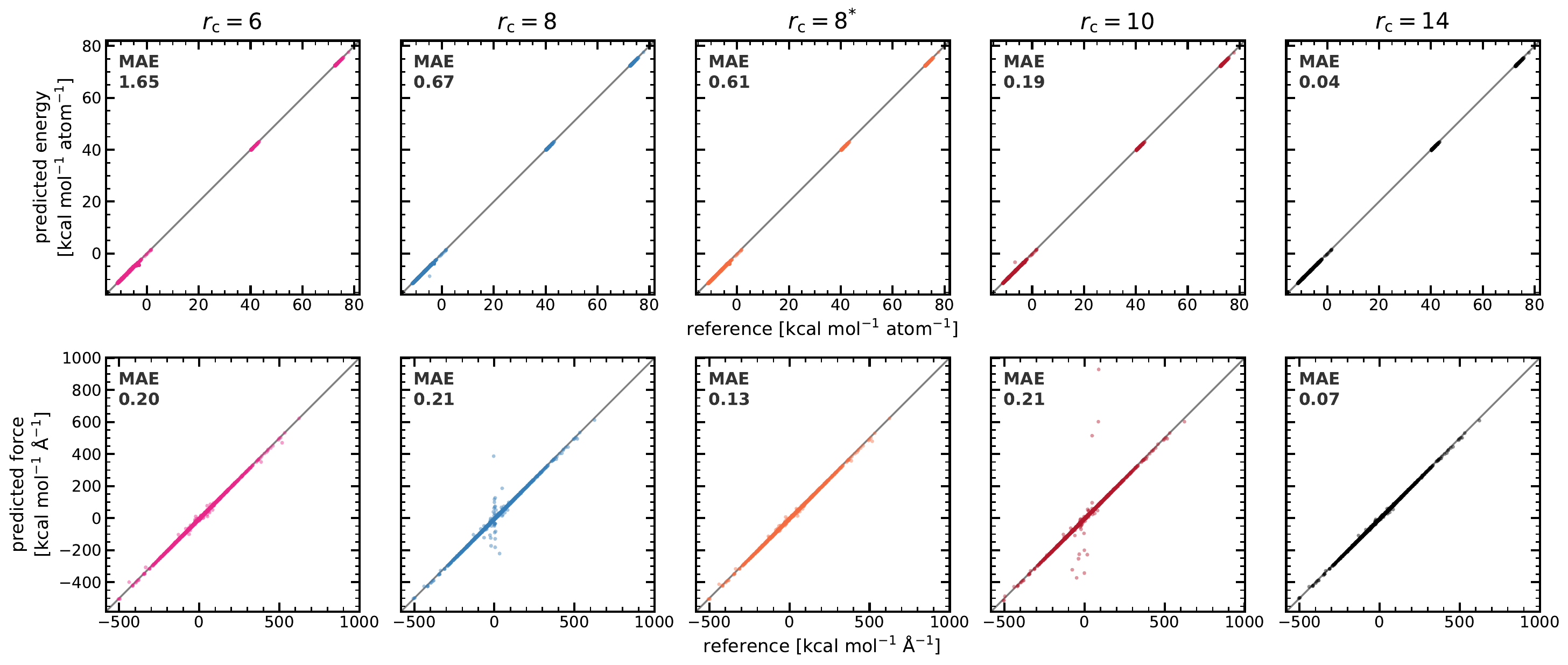}
  \caption{Predicted against reference energies (top, per atom) and
    force components (bottom) on the 1850-structure validation set,
    for the five models of Table~\ref{tab:cutoff_ladder}; mean
    absolute errors are inset and each row shares a common
    scale. Energies are referenced to each model's own validation
    mean, absolute energies carrying a per-element bias that differs
    between independently trained models. The energy error falls by a
    factor of forty across the ladder while the force error does not.}
  \label{sifig:cutoff_parity}
\end{figure}

\begin{table}[htbp]
\centering
\caption{Statistical measure energy difference between $[\Delta
    E_{\mathrm{HF}}^{(n)}+ \Delta E_{\mathrm{corr}}^{(1+2)}]$ and
  $E_{\mathrm{DLPNO-MP2}}^{(n)}$ for different cluster sizes. MAE and
  RMSE are in kcal/mol.}
\small
\renewcommand{\arraystretch}{1.25}
\setlength{\tabcolsep}{18pt}
\setlength{\arrayrulewidth}{0.8pt}
\begin{tabular}{|c|c|c|c|}
\hline
\textbf{Cluster size} & $\boldsymbol{R^2}$ & \textbf{MAE} & \textbf{RMSE} \\
\hline
3  & 1.000 & 0.005 & 0.009 \\ \hline
4  & 1.000 & 0.017 & 0.029 \\ \hline
5  & 1.000 & 0.027 & 0.035 \\ \hline
6  & 1.000 & 0.041 & 0.054 \\ \hline
7  & 1.000 & 0.053 & 0.072 \\ \hline
8  & 1.000 & 0.075 & 0.098 \\ \hline
9  & 1.000 & 0.113 & 0.136 \\ \hline
10 & 1.000 & 0.133 & 0.169 \\ \hline
11 & 1.000 & 0.204 & 0.228 \\ \hline
12 & 1.000 & 0.218 & 0.250 \\ \hline
13 & 0.999 & 0.301 & 0.332 \\ \hline
14 & 0.999 & 0.374 & 0.398 \\ \hline
15 & 1.000 & 0.470 & 0.491 \\ \hline
16 & 0.999 & 0.603 & 0.623 \\ \hline
17 & 1.000 & 0.709 & 0.720 \\ \hline
18 & 0.999 & 0.817 & 0.825 \\ \hline
20 & 0.998 & 0.846 & 0.895 \\ \hline
\end{tabular}
\label{sitab:cluster_metrics}
\end{table}

\bibliography{refs}

\end{document}